\documentclass[aps , pra , a4paper, twocolumn, 10pt, superscriptaddress, showpacs  ,hidelinks,showkeys, longbibliography,nofootinbib]{revtex4-2}

\usepackage[table]{xcolor}
\usepackage[hidelinks]{hyperref}

\usepackage{siunitx}

\usepackage[caption=false]{subfig}

\usepackage{amssymb, acronym, graphicx}
\usepackage{orcidlink, adjustbox}
\usepackage{lipsum, ulem}
\usepackage{graphics}
\usepackage{array, physics, float}
\usepackage{amsmath, amssymb, amsfonts, placeins}

\usepackage{color,soul}
\usepackage{comment}
\usepackage[capitalise]{cleveref}

\usepackage{silence}
\AtBeginDocument{\RenewCommandCopy\qty\SI}
\ExplSyntaxOn
\msg_redirect_name:nnn { siunitx } { physics-pkg } { none }
\ExplSyntaxOff

\usepackage{xurl}

\begin{document}

\title{Squeezed vacuum enabled Coherent anti-Stokes Raman Spectroscopy}
\author{Astrid Johanna Maria Bergman \orcidlink{0009-0008-0238-6185}  } 
\email{astb@kth.se} 
\thanks{Corresponding author}      
\author{Erik Anders Torsten Svanberg \orcidlink{0009-0004-4771-8295}  }
\email{esvanb@kth.se} 
\thanks{Corresponding author}      
\author{Vaishali Badrish Adya \orcidlink{0000-0003-4955-6280}  }
\affiliation{Department of Applied Physics, KTH Royal Institute of Technology, Albanova University Center, 106 91 Stockholm, Sweden}

\begin{abstract}
Optical sensing of biological samples is constrained by low damage thresholds, which limit the usable input power and leave the signal-to-noise ratio ultimately bounded by shot noise. Coherent anti-Stokes Raman spectroscopy (CARS) enables rapid, label-free chemical imaging, and squeezed light offers a route beyond the shot noise limit without increasing the optical power. We propose a squeezed vacuum enabled CARS scheme in which $\chi^{(2)}$ optical parametric amplifiers placed before and after a Raman active sample generate and recombine broadband two mode squeezing in the Stokes and anti-Stokes fields, forming an SU(1,1)-like gain-sensing interferometer. We model loss at different stages of the system and we compare summed mean-intensity detection with combined- and separate homodyne detection using the minimum detectable Raman gain. For symmetric signal and idler losses, summed intensity detection provides the highest sensitivity, outperforming homodyne detection by a factor of two (3\,dB) in the lossless case. Homodyne readout nevertheless offers practical advantages, including reduced detector-bandwidth requirements and operation without the second amplifier. Loss between the sample and the second amplifier is the most detrimental for sensitivity, whereas detection loss has the smallest effect. When the signal and idler fields experience asymmetric losses inside the interferometer, equal-weight detection is no longer optimal; optimising the relative weighting of the two fields improves the sensitivity of intensity detection by more than a factor of four (6\,dB) compared to the unoptimised case. We also compare the scheme with conventional coherently seeded CARS at equal Stokes photon number, showing the sensitivity improvement. These results establish a flexible route toward broadband quantum-enhanced CARS for power-limited biological and organic samples.
\end{abstract}

\keywords{squeezed light, two-mode squeezed vacuum, quantum-enhanced spectroscopy, SU(1,1) interferometry, optical parametric amplification, homodyne detection}

\maketitle

\section{Introduction}\label{sec:Introduction}

Squeezed states of light are nonclassical states in which the uncertainty of one field quadrature is reduced below the vacuum level, or shot noise, at the expense of increased uncertainty in the conjugate quadrature. They are commonly generated through nonlinear optical processes involving either \(\chi^{(2)}\) or \(\chi^{(3)}\) interactions and constitute an important resource for continuous-variable quantum communication \cite{fletcherOverviewCVMDIQKD2025, nguyenPracticalContinuousvariableQuantum2026, usenkoContinuousvariableQuantumCommunication2025a} and computing \cite{yokoyamaFullstackAnalogOptical2026, andersenHybridDiscreteContinuousvariable2015, huangVastWorldQuantum2026}. Squeezed light is also used to enhance precision metrology, including gravitational wave detection \cite{GW1,GW2,GW3} and biological sensing and imaging \cite{michaelSqueezingenhancedRamanSpectroscopy2019, casacioQuantumenhancedNonlinearMicroscopy2021, bowenQuantumLightMicroscopy2023}, for example via coherent Raman scattering (CRS). 

CRS is a family of label-free, third-order nonlinear optical techniques in which a pump field at frequency \(\omega_p\) and a Stokes field at \(\omega_{St}\) interact coherently with a sample. When the frequency difference \(\omega_p-\omega_{St}\) matches a Raman-active molecular vibration, the fields drive a vibrational coherence that strongly enhances the nonlinear response. CRS therefore yields signals far stronger than spontaneous Raman scattering, enabling rapid chemical imaging. The two main CRS modalities are stimulated Raman spectroscopy (SRS) and coherent anti-Stokes Raman spectroscopy (CARS).

In SRS~\cite{andradeQuantumenhancedContinuouswaveStimulated2020, lassenQuantumenhancedRamanSpectroscopy2023a, akatevBroadlyTunableQuantumenhanced2026}, the vibrational coherence mediates energy transfer from the pump to the Stokes field, which is detected as stimulated Raman gain (loss) in the Stokes (pump) field \cite{SRS1,SRS2}. Because the signal is a small modulation on a bright input beam, its sensitivity is limited by the quantum noise of that beam. Squeezed light can reduce this noise \cite{schlawinTheoryQuantumenhancedStimulated2026}, and quantum-enhanced SRS with signal-to-noise ratio (SNR) improvements of up to $3.6$\,dB compared to coherent states has been demonstrated experimentally~\cite{casacioQuantumenhancedNonlinearMicroscopy2021,andradeQuantumenhancedContinuouswaveStimulated2020,akatevBroadlyTunableQuantumenhanced2026}.

In this work, we focus on CARS, a four-wave-mixing process governed by \(\chi^{(3)}\). In the degenerate configuration, where the pump also serves as the probe, the nonlinear interaction converts two pump photons into a Stokes photon and an anti-Stokes photon at \(\omega_{aSt}=2\omega_p-\omega_{St}\) \cite{chengCoherentAntiStokesRaman2007}. In conventional CARS, an incident field seeds the Stokes mode and stimulates the pair-generation process, and the generated anti-Stokes field is detected. Unlike SRS, the CARS signal is emitted into a new optical mode. The anti-Stokes signal is highly directional, facilitating efficient collection, and because it is blue-shifted from both excitation fields, it is readily isolated by spectral filtering \cite{CARS1999}. However, interference between the resonant response and the nonresonant electronic contribution to \(\chi^{(3)}\) distorts the spectrum and limits sensitivity. Shot noise imposes a further fundamental limit, motivating quantum-enhanced CARS implementations based on squeezed light.

\begin{figure*}[htb!]
  \centering
  \includegraphics[width=0.95\textwidth]{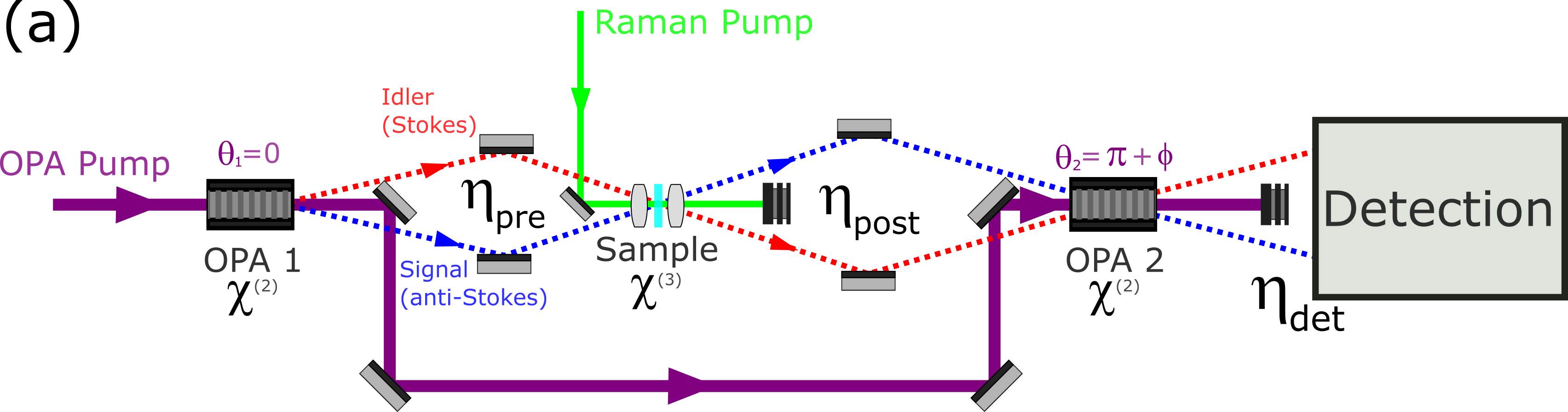} 
  \centering
  \includegraphics[width=0.3\textwidth]{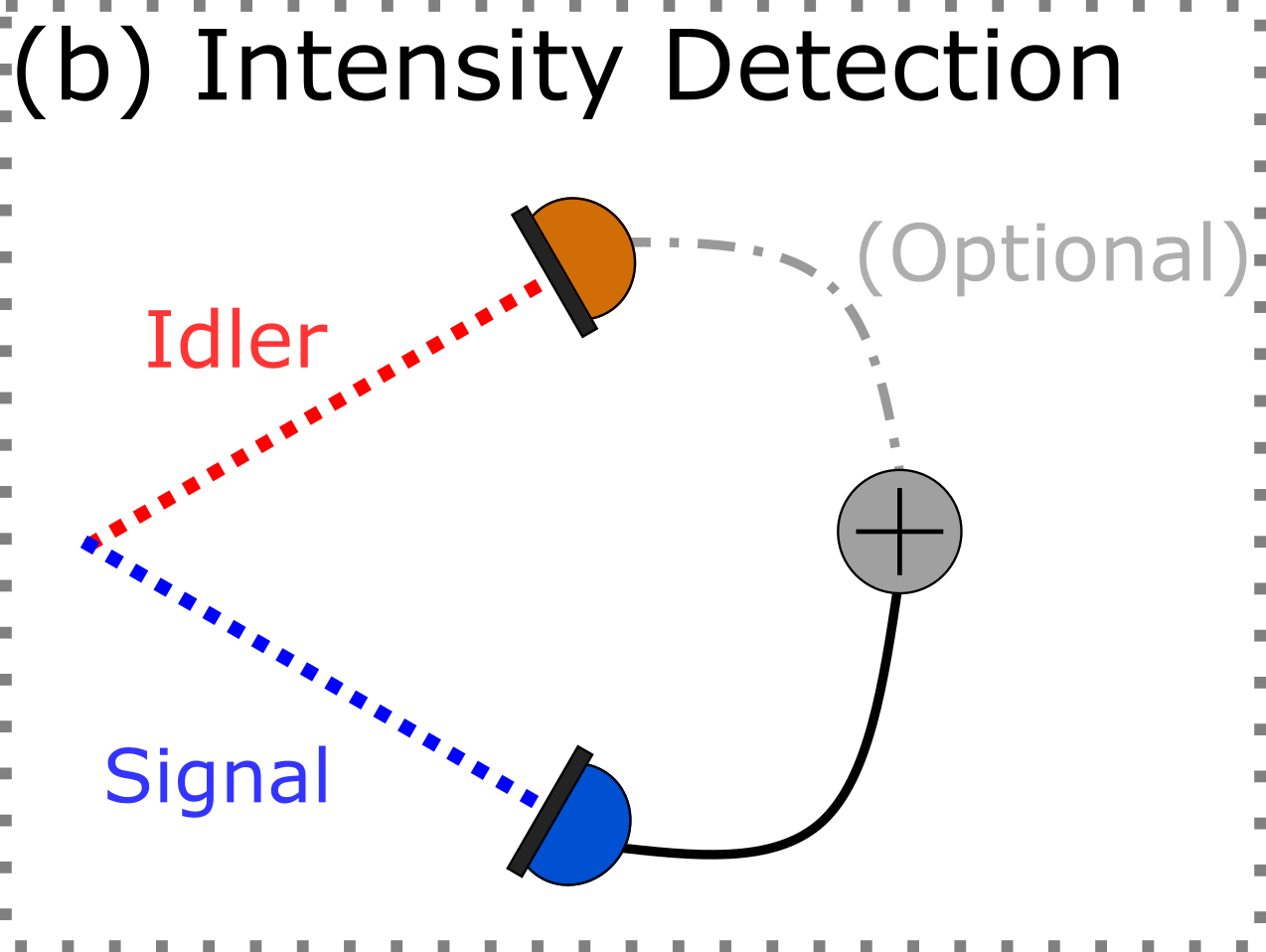} 
  \includegraphics[width=0.3\textwidth]{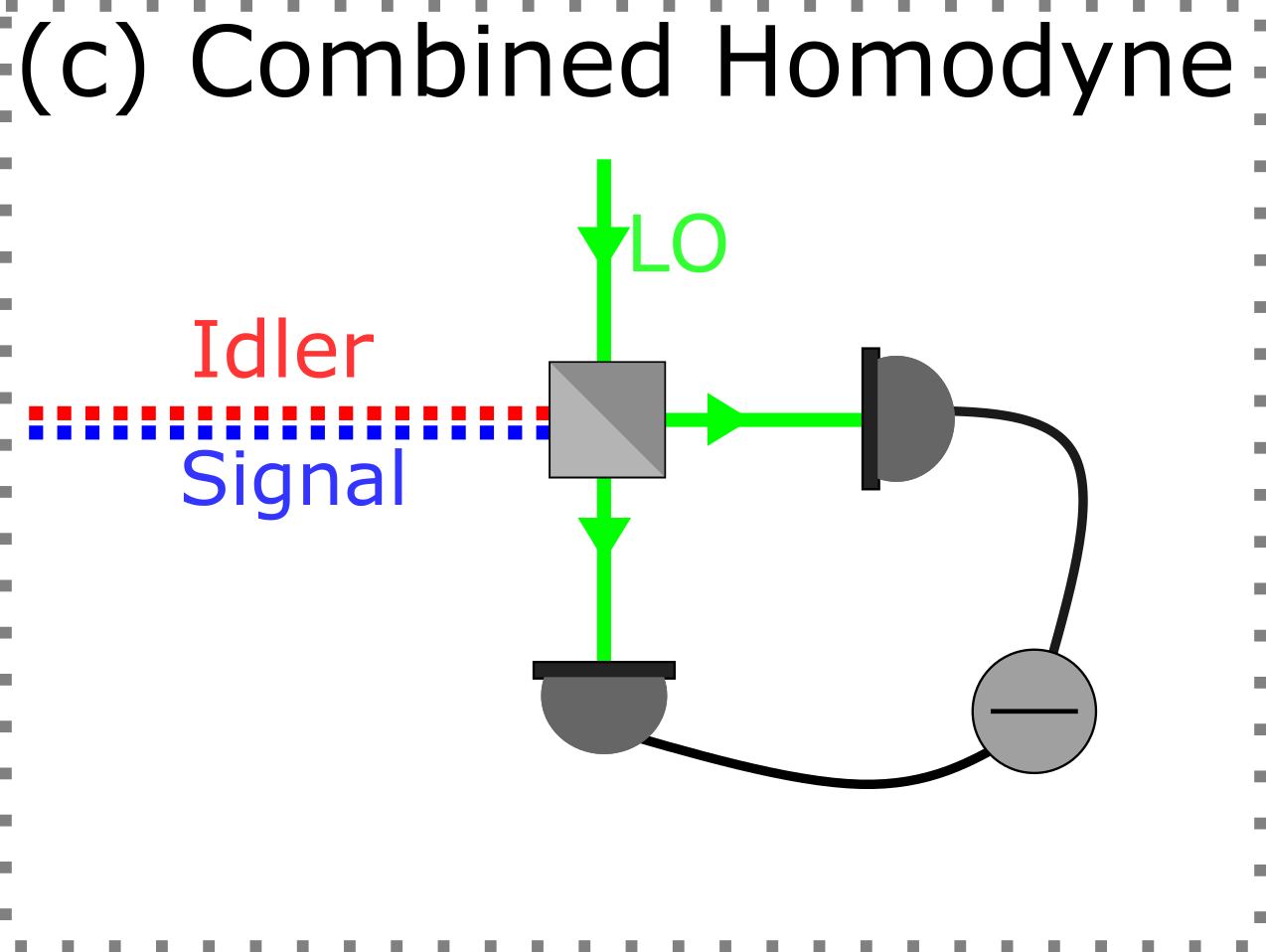} 
  \includegraphics[width=0.3\textwidth]{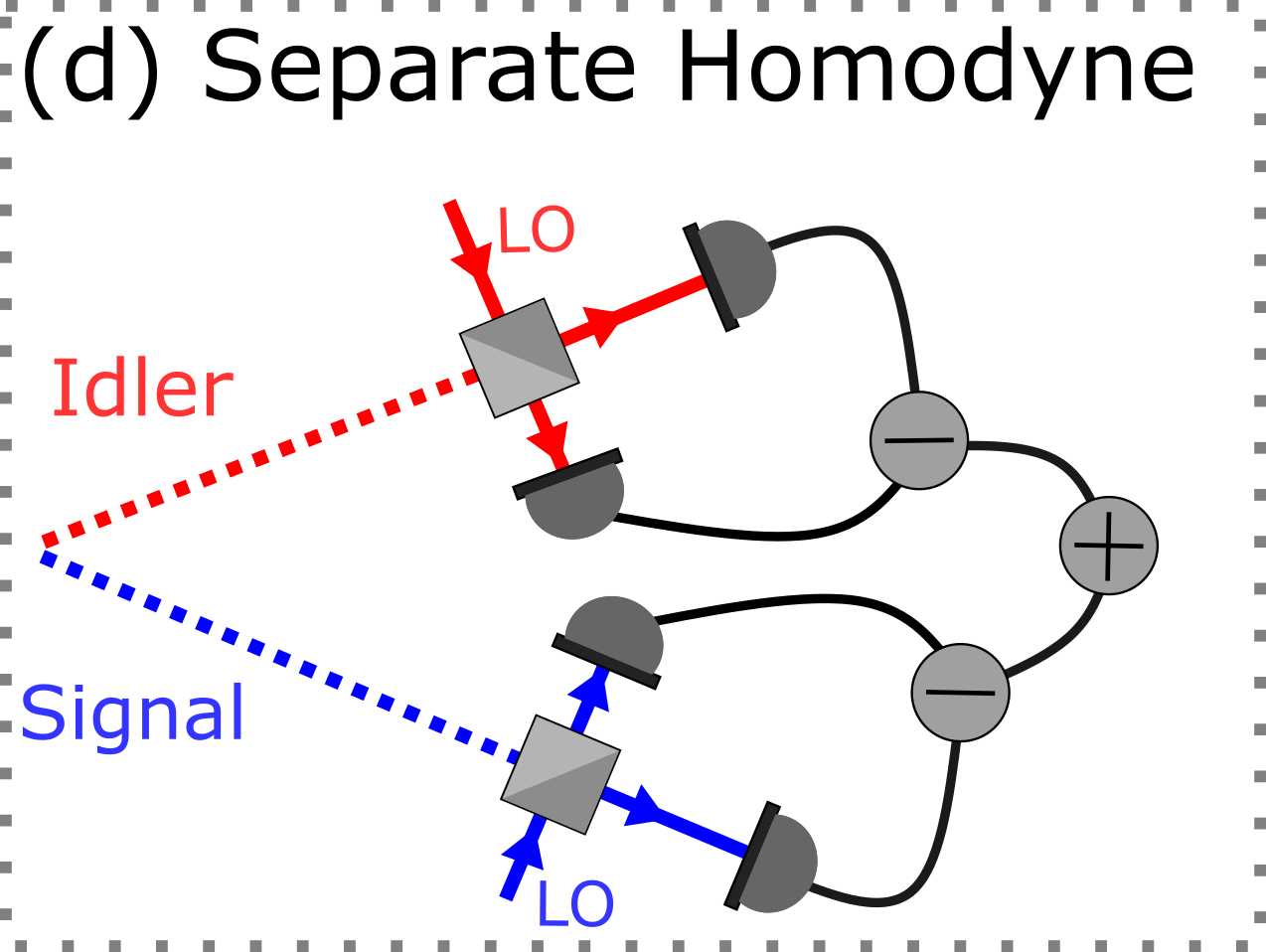} 
  \caption{Schematic setup for squeezed vacuum enabled CARS. (a)  Possible experimental configuration. Parametric amplification before and after the sample is provided by $\chi^{(2)}$ nonlinearities, whereas the sample response is governed by a $\chi^{(3)}$ nonlinearity. The pre-sample, post-sample, and detection efficiencies are indicated, together with the relative phases of OPA1 and OPA2. Panels (b)–(d) show alternative detection schemes. (b) Mean intensity detection, for example using photodetectors. Either the signal or idler alone, or both fields, can be detected. (c) Combined homodyne detection: the combined signal and idler fields are measured using a local oscillator (LO) at their central frequency. (d) Separate homodyne detection: the signal and idler fields are measured separately, and the resulting measurements are combined electronically. }
  \label{fig:DetectionMethods}
\end{figure*}

Squeezed light has been investigated for CARS in several ways. One approach uses either a single-mode squeezed pump or two-mode squeezing between the pump and Stokes fields~\cite{SingleAndTwoModeCARS}. A second approach, proposed by Michael et al.~\cite{michaelSqueezingenhancedRamanSpectroscopy2019} and further studied by Kumar et al.~\cite{kumarEnhancementSensitivityCoherent2025}, uses an SU(1,1)-like configuration in which the Stokes and anti-Stokes modes form a two-mode squeezed state. In this scheme, $\chi^{(3)}$ optical parametric amplifiers (OPAs) generate the two-mode squeezed light, and the Raman interaction in the sample is treated as an equivalent four-wave-mixing process, with a single pump driving both the OPAs and the Raman interaction. This causes the resonant interaction in the sample to be enhanced, whilst the nonresonant background is suppressed. Whereas a conventional SU(1,1) interferometer senses phase shifts~\cite{SU11Review}, this scheme measures changes in the Raman gain.

Here, we propose an alternative SU(1,1)-like configuration based on $\chi^{(2)}$ OPAs. Compared with the $\chi^{(3)}$ OPAs considered by Michael et al.~\cite{michaelSqueezingenhancedRamanSpectroscopy2019}, $\chi^{(2)}$ OPAs offer several advantages. Their strong nonlinearity enables high squeezing levels, with up to 15\,dB demonstrated in bulk devices~\cite{vahlbruchDetection15DB2016a} and up to 12\,dB in waveguides~\cite{haGeneration12DB2026}, together with broad, flat squeezing bandwidths~\cite{6dBThz,TFLN7THzSqz,THzSqueezingDispersion,THzSqueezingMeasurement}. Centimetre-scale $\chi^{(2)}$ devices also avoid the spontaneous Raman and guided acoustic-wave Brillouin scattering noise that limits fibre-based squeezed-light sources~\cite{shelbyBroadBandParametricDeamplification1986}, as well as the detrimental effects of self- and cross-phase modulation~\cite{zhangSqueezedLightNanophotonic2021}.

In our configuration (Fig.~\ref{fig:DetectionMethods}a), two $\chi^{(2)}$ OPAs separated by a Raman-active sample form an SU(1,1)-like interferometer. One pump, at frequency $\omega_{\text{OPA}}$, drives both OPAs to generate broadband two-mode squeezed light, with the signal and idler at the anti-Stokes and Stokes frequencies respectively ($\omega_{\text{OPA}} \to \omega_{St}+\omega_{aSt}$), while a second pump, at frequency $\omega_{p}=\omega_{\text{OPA}} /2$, drives the Raman interaction in the sample ($2\omega_p\to \omega_{St}+\omega_{aSt}$). The two pumps can be phase locked using optical frequency combs~\cite{diddamsOpticalFrequencyCombs2020} or digitally enhanced interferometric techniques~\cite{karlssonDigitallyEnhancedMultiwavelength2026}.

We analyse this configuration under realistic optical loss conditions. We model optical losses before and after the sample, as well as finite detection efficiency, and compare the resulting sensitivity for intensity and homodyne detection. We further examine how unbalanced gains in the two OPAs affect each detection scheme, and identify how the optimal detection scheme depends on loss asymmetries in the Stokes and anti-Stokes modes. 

A key practical requirement for this configuration is access to Raman shifts of biological interest. Shifts near $3000\,\mathrm{cm}^{-1}$ ($\sim$90\,THz), corresponding to C--H stretching modes, are particularly important. In extracellular vesicles of $\sim$100\,nm diameter, such as exosomes, C--H stretching dominates the Raman spectrum, and its strength depends on the lipid-to-protein ratio~\cite{CHBondsRaman,CHgood1,CHgood2,CHgood3}. Because exosomes inherit altered lipid profiles from tumour cells, this ratio provides information about their parent cells. Such samples particularly benefit from quantum enhancement: their low damage thresholds limit the total optical power that can be applied, so the SNR cannot be increased arbitrarily by raising the input power~\cite{andradeQuantumenhancedContinuouswaveStimulated2020,akatevBroadlyTunableQuantumenhanced2026}.

Accessing this spectral region places demanding requirements on the OPAs, since the signal and idler are separated by twice the Raman shift. State-of-the-art periodically poled waveguides generate squeezed light with bandwidths of a few THz, limited by phase matching conditions~\cite{THzSqueezingDispersion,THzSqueezingMeasurement}. Dispersion engineering can extend this bandwidth~\cite{fangBroadbandQuantumPhoton2026,100THzSPDC}, and parametric down-conversion with bandwidths of up to 100\,THz has been demonstrated in thin-film lithium niobate~\cite{100THzSPDC}. However, a single waveguide need not cover the full $\sim$180\,THz span. For example, an OPA pumped at 532\,nm can generate two-mode squeezed signal and idler fields near 810 and 1550\,nm, separated by 177\,THz, with a Raman pump around 1064\,nm. A full bandwidth of 6\,THz around each mode then covers Raman shifts from 2847 to 3047\,$\mathrm{cm}^{-1}$. The full spectral range can be covered by combining temperature tuning of the quasi-phase-matching condition~\cite{QPM} with waveguides designed for different signal and idler wavelengths. Alternatively, one can also use quantum up-conversion techniques to generate the two-mode squeezed light~\cite{vollmerQuantumUpConversionSqueezed2014}. 

Our model makes the following simplifying assumptions. We consider only the interacting signal and idler modes and neglect higher-order spatial modes. We also neglect detector dark noise, as well as all nonlinear effects other than parametric amplification in the OPAs and the four-wave-mixing Raman interaction in the sample.

The paper is organised as follows. Section~\ref{sec:Framework} introduces the analytical framework and extends it to include optical losses before and after the sample as well as finite detection efficiency. Sections~\ref{sec:IntensityDet}--\ref{sec:DualHomodyne} present three detection schemes: intensity detection (ID) of the summed signal and idler fields, homodyne detection (HD) of the combined signal and idler modes, and separate HD of each mode. Section~\ref{sec:Comparison} compares their performance for different losses and OPA gains, including unbalanced gains. Section~\ref{sec:UnevenLoss} then considers the effect of asymmetric signal and idler losses.  Section~\ref{sec:Conclusion} summarises our conclusions.

\section{Squeezed vacuum enabled Raman framework}\label{sec:Framework}

Following Michael et al.~\cite{michaelSqueezingenhancedRamanSpectroscopy2019}, we model OPA1, the Raman sample, and OPA2 as Bogoliubov transformations acting on the signal and idler modes:
\begin{align}
    & \hat{a}_{s,i}^{\text{(1)}} = \cosh(R_1) \hat{a}_{s,i}^{\text{(0)}} + \sinh(R_1)\hat{a}_{i,s}^{\text{(0)}\, \dagger}, \label{eq:OPA1}\\
    & \hat{a}_{s,i}^{\text{(2)}} = \cosh(r) \hat{a}_{s,i}^{\text{(1)}} e^{i\pi/4} + \sinh(r)\hat{a}_{i,s}^{\text{(1)}\, \dagger} e^{-i\pi/4}, \label{eq:raman} \\
    &  \hat{a}_{s,i}^{\text{(3)}} = \cosh(R_2) \hat{a}_{s,i}^{\text{(2)}} e^{i(\pi/4 + \phi/2)} \nonumber \\
    &\quad \quad\quad+ \sinh(R_2)\hat{a}_{i,s}^{\text{(2)}\, \dagger} e^{-i(\pi/4 + \phi/2)},\label{eq:OPA2}
\end{align}
where $\hat{a}_{s,i}$ denotes the annihilation operators for the signal ($s$) and idler ($i$) modes, and $R_1$ and $R_2$ denote the squeezing gain parameters of OPA1 and OPA2, respectively. The parameter $r$ is the Raman gain of the sample and is the quantity to be estimated, since it is set by the strength of the Raman response.

We consider only the case of squeezed vacuum-seeded Raman scattering, meaning that the initial input fields, $\hat{a}_{s,i}^{\text{(0)}}$, are vacuum states. If the two OPAs have equal squeezing factors $R_1=R_2$ and relative phase $\pi$, the squeezing generated by the first OPA is perfectly cancelled by the second OPA. The relative phases must be stabilised by phase locking, e.g.~coherent locking~\cite{CoherentLocking} or other methods~\cite{QuantumNoiseLocking,Locking1,Locking2}. To allow for an arbitrary locking set point, we include an adjustable phase shift $\phi$ in the phase of the second OPA. The quantity $\theta_2-\theta_1  = \pi + \phi$ (see Fig.~\ref{fig:DetectionMethods}a) is then the relative phase between the two OPAs. Further, in the above field transformations we have assumed that the phase associated with the Raman interaction is $\pi/2$, corresponding to a resonant response. Far from resonance, this phase approaches zero on the low-frequency side and $\pi$ on the high-frequency side. In the weak-interaction limit, $r\ll1$, the nonresonant contributions cancel for balanced OPA gains, i.e.~when $R_1=R_2$ and $\phi=0$~\cite{michaelSqueezingenhancedRamanSpectroscopy2019}.

Loss in the system is modelled by coupling the signal and idler fields to independent vacuum fields ($\hat{b}_{s,i}$) on a beam splitter,
\begin{align}
    \hat{a}_{s,i}^{(j)'} = \sqrt{\eta_{s,i}}\hat{a}_{s,i}^{(j)} + \sqrt{1-\eta_{s,i}}\hat{b}_{s,i}^{(j)}, \label{eq:loss}
\end{align}
where $\eta_{s,i}$ is the efficiency, which may differ in the signal and idler fields. The index $j=1,\,2,\,3$ is the same as in Eqs.~\eqref{eq:OPA1}--\eqref{eq:OPA2}, and the above equation therefore encompasses losses introduced at different stages of the interferometer; between OPA1 and the sample ($j=1,\,\eta_{\text{pre}}$), between the sample and OPA2 ($j=2,\,\eta_{\text{post}}$) and after OPA2 ($j=3,\,\eta_{\text{det}}$), see Fig.~\ref{fig:DetectionMethods}a. Many sources constitute the total loss; $\eta_\text{pre}$ includes propagation and out-coupling loss from OPA1 and in-coupling loss into the sample; $\eta_\text{post}$ covers internal losses in the sample and out-coupling from it as well as in-coupling into OPA2; $\eta_\text{det}$ encompasses propagation and out-coupling loss in OPA2 and quantum efficiency of the detectors. In Sec.~\ref{sec:UnevenLoss} we further consider unequal losses in signal and idler.

To be able to compare the different detection methods we use the squared minimum detectable Raman gain as our metric \cite{michaelSqueezingenhancedRamanSpectroscopy2019},
\begin{align} \label{eq:rmin}
    r_{\min}^2 = \frac{\Delta^2 \hat{M}}{|\partial_r \langle \hat{M}\rangle|^2} \Bigg|_{r\to 0},
\end{align}
where $\hat{M}$ is the  measurement operator defined in Sec.~\ref{sec:IntensityDet}--\ref{sec:DualHomodyne} and $\Delta^2$ denotes the variance. The result is normalised to the case of vacuum, $r^2_\text{vac}=r_{\min}^2(R_1=R_2=0)$ and no loss, i.e.~the compared property is minimum detectable gain improvement over vacuum, meaning that a lower value corresponds to greater sensitivity. The vacuum seeded limit $r^2_\text{vac}$ varies between detection schemes, and for comparability all detection schemes have therefore been normalised to the sum ID scheme described in Sec.~\ref{sec:IntensityDet}, which provides the best sensitivity. In Appendix~\ref{app:Coherent_seeding}, we additionally benchmark the proposed schemes against conventional coherently seeded CARS and the quantum Cram\'er--Rao bound (QCRB). 

Since $r_{\min}$ is the Raman gain at which the signal equals the noise, the (power) SNR for a small gain $r$ is $\text{SNR}=r^2/r_{\min}^2$. The normalised minimum detectable gain $r_{\min}^2/r_{\text{vac}}^2$ is therefore the inverse of the SNR improvement, and its value in dB directly gives the SNR improvement~\cite{janaSensitivityEvaluationSU112026a}.

\section{Detection methods}

All detection schemes below act on the detected fields, $\hat{a}^{\text{fin}}_{s,i}$. They are defined by alternately applying the transformations in Eqs.~\eqref{eq:OPA1}--\eqref{eq:OPA2} and the loss introduced in Eq.~\eqref{eq:loss}, i.e.~we replace the field operators on the right hand side of Eqs.~\eqref{eq:raman} and \eqref{eq:OPA2} by their primed equivalent, reducing the final field to $\hat{a}^{\text{fin}}_{s,i}=\hat{a}^{(3)'}_{s,i}$. Each of the vacuum modes representing the loss channels, $\hat{b}_{s,i}^{(j)},\, j=1,2,3$, are independent of each other. Below we will only consider loss at one stage of the interferometer at a time, setting the efficiency to unity for the other stages.

\subsection{Sum mean intensity detection} \label{sec:IntensityDet}

Previous work by Michael et al.~\cite{michaelSqueezingenhancedRamanSpectroscopy2019} considered only the mean ID of a single field. We extend these calculations to the detection of the sum of the signal and idler fields, Fig.~\ref{fig:DetectionMethods}b, defined by the operator
\begin{align} \label{eq:sumID}
    \hat{N}_\text{tot}=\hat{a}_s^{\text{fin}\dagger} \hat{a}^{\text{fin}}_s + \lambda \hat{a}_i^{\text{fin}\dagger} \hat{a}^{\text{fin}}_i, 
\end{align}
where $\lambda$ is the relative weight of the idler contribution. Both fields can be detected simultaneously, either with spectrometers suited to the signal and idler wavelength ranges, which provide broadband, spectrally resolved detection, or with two photodetectors whose photocurrents are combined electronically. In both cases, the signal and idler are recorded separately, so $\lambda$ can be applied electronically or in post-processing.

\subsection{Combined homodyne detection}\label{sec:Homodyne}

In the combined HD scheme, the signal and idler fields are interfered with a local oscillator (LO) at a beam splitter, as shown in Fig.~\ref{fig:DetectionMethods}c. The LO frequency is chosen to lie midway between the signal and idler frequencies, such that $\omega_{\mathrm{LO}}=\omega_p=(\omega_s+\omega_i)/2$ \cite{BasicHD}. The measured joint quadrature is represented by the operator
\begin{align} 
    \hat{X}_\gamma^2 =& \left(e^{-i\gamma}(\hat{a}^{\text{fin}}_s + \hat{a}^{\text{fin}}_i) + e^{i\gamma} (\hat{a}^{\text{fin}\dagger}_s + \hat{a}^{\text{fin}\dagger}_i)\right)^2, 
    \label{eq:homodyne_operator}
\end{align}
where $\gamma$ denotes the phase of the LO. We use the convention $\hbar = 2$, for which the vacuum quadrature variance is unity. The vacuum-seeded interferometer introduces no coherent displacement, so the output quadratures have zero mean, $\langle\hat{X}_\gamma\rangle=0$, for all $\gamma$. We therefore consider the squared quadrature operator $\hat{X}_\gamma^2$. Its expectation value, $\langle\hat{X}_\gamma^2\rangle$, equals the quadrature variance and characterises the quadrature noise. Accordingly, the variance term in Eq.~\eqref{eq:rmin} becomes the variance of the squared quadrature observable:
\begin{equation}
\Delta^2\!(\hat{X}_\gamma^2)
=
\left\langle
\left(
\hat{X}_\gamma^2-\langle\hat{X}_\gamma^2\rangle
\right)^2
\right\rangle 
=
\langle\hat{X}_\gamma^4\rangle
-\langle\hat{X}_\gamma^2\rangle^2 
\end{equation}

In practice, this HD scheme is challenging to implement because the signal and idler frequencies are separated by above a hundred THz, whereas conventional balanced photodetectors typically have maximum bandwidths on the order of tens of GHz~\cite{GHzDet1, GHzDet2, GHzDet3}. Moreover, achieving both high detection efficiency and sufficient shot-noise clearance over such bandwidths remains challenging~\cite{wilkenHighlyEfficientPhotodetector2025, inoueMulticoreUltrafastOptical2023, kawasakiBroadbandGenerationTomography2024a, shakedLiftingBandwidthLimit2018}. The corresponding beat frequencies therefore lie beyond the bandwidth available for direct electronic detection, motivating the use of two separate homodyne detectors. 

\subsection{Separate homodyne detection}\label{sec:DualHomodyne}

The separate HD scheme is shown in Fig.~\ref{fig:DetectionMethods}d. The signal and idler fields are separated and measured independently using two homodyne detectors, each with an LO matched to the frequency of the corresponding field. The resulting photocurrents are combined electronically. This approach requires a substantially smaller detection bandwidth than the combined HD scheme, since neither detector must resolve the frequency separation between the signal and idler fields. However, each LO must be phase coherent with its respective field, which can be achieved, for example, by phase locking the LOs to the OPA pump. The resulting joint measurement is described by the operator
\begin{align} \label{eq:combHD}
    \hat{X}_{\gamma,\varphi}^2 =& \Big((e^{-i\gamma}\hat{a}^{\text{fin}}_s+ e^{i\gamma} \hat{a}^{\text{fin}\dagger}_s) \nonumber \\
    &\quad+ \lambda (e^{-i\varphi}\hat{a}^{\text{fin}}_i+ e^{i\varphi} \hat{a}^{\text{fin}\dagger}_i)\Big)^2,
\end{align}
where $\gamma$ and $\varphi$ denote the phases of the two LOs, and $\lambda$ denotes the relative weighting of the corresponding homodyne photocurrents. As in the combined HD scheme, the expectation value of the measured quadrature vanishes for a vacuum-seeded input and we therefore consider the above squared operator.
For vacuum input and balanced losses, the minimum detectable sample gain is obtained for balanced weighting, $\lambda=1$. Using balanced weighting and appropriately chosen LO phases, the separate HD scheme is equivalent to the combined HD scheme. Experimentally, however, separate HD may be preferable because it imposes a substantially lower detector bandwidth requirement. Moreover, conventional balanced HD strongly suppresses common-mode LO noise. The photocurrent scales with the LO amplitude, helping raise the measured signal above the electronic noise floor and enabling shot-noise-limited operation \cite{appelElectronicNoiseOptical2007}.

We set $\lambda=1$ in the comparisons below and treat the two HD schemes as theoretically equivalent. The effects of asymmetric loss are examined in Sec.~\ref{sec:UnevenLoss}.

\section{Comparison of detection methods} \label{sec:Comparison}

\begin{figure}[htb!]
    \centering    
    \includegraphics[width=0.48\textwidth]{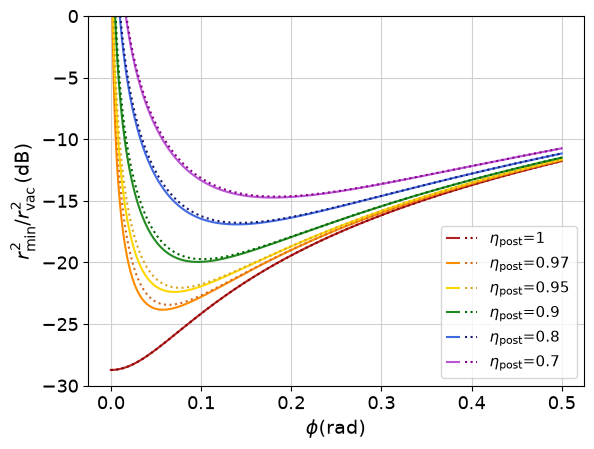}
    \caption{Minimum detectable gain improvement over vacuum as a function of OPA2 phase angle $\phi$ for detection based on the mean intensity of a single output field (dotted curves) or the summed signal and idler intensities (solid curves). The curves correspond to different optical efficiencies between the Raman sample and OPA2, with $R_1=R_2=2$. For any non-zero loss in this region, summing the two intensities provides a greater improvement than detecting a single field. }
    \label{fig:NsNtotLoss}
\end{figure}

Fig.~\ref{fig:NsNtotLoss} compares ID of a single output field with ID of the total signal and idler photon number, defined in Eq.~\eqref{eq:sumID}, with loss occurring between the sample and OPA2. For any non-zero loss, detecting both the signal and idler fields yields a smaller minimum detectable Raman gain than detecting either field alone. However, the improvement sum ID provides is less than $0.5$\,dB for all levels of loss in Fig.~\ref{fig:NsNtotLoss}, showing only marginal improvement over single ID, especially for lossy systems. This behaviour follows from the photon-pair correlations generated by the squeezing interaction. In the absence of loss, the signal and idler photon numbers are perfectly correlated: measuring either field therefore provides the same information as measuring both. Loss degrades the photon-number correlation; nevertheless, joint detection of both fields recovers part of the missing information by exploiting the residual pairwise correlations.

\begin{figure*}[htb!]
  \centering
  \includegraphics[width=0.99\textwidth]{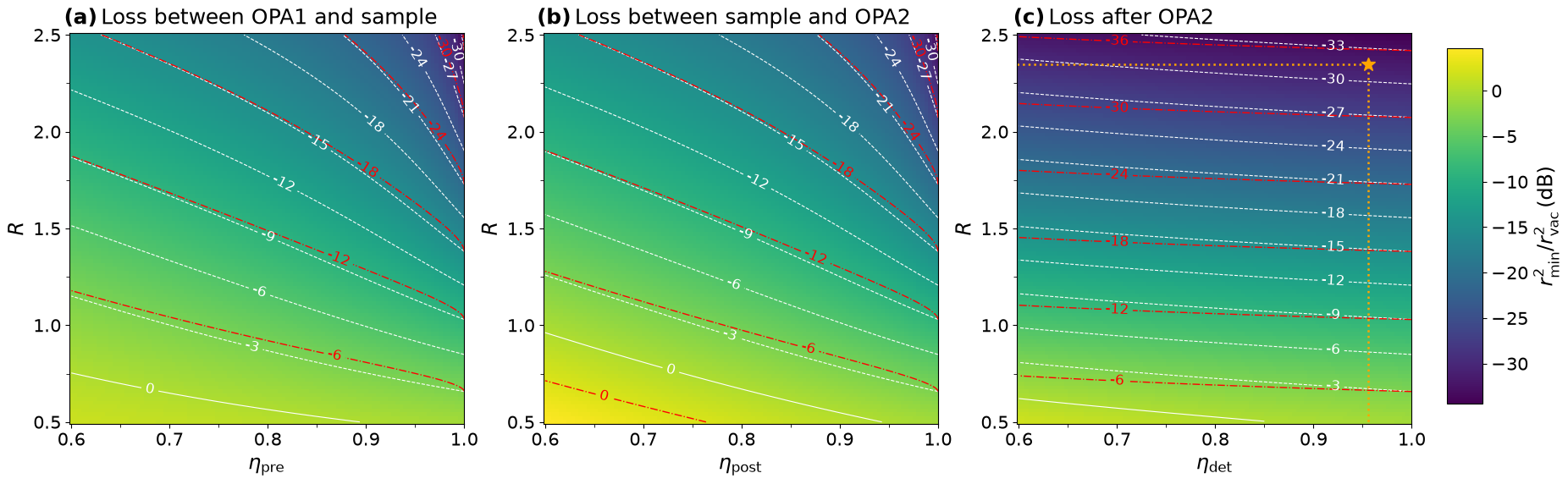} 
  \caption{Contour plots of the detectable gain improvement obtained with HD (background, white dashed lines) and sum ID (red dash-dotted lines) as functions of the OPA gains, $R_1=R_2=R$, and the transmission efficiency, $\eta$. Loss is introduced (a) between OPA1 and the sample ($1-\eta_{\text{pre}}$), (b) between the sample and OPA2 ($1-\eta_{\text{post}}$), and (c) after OPA2 ($1-\eta_{\text{det}}$). The orange star denotes the state of the art in single-pass waveguide squeezers \cite{haGeneration12DB2026}. The LO and OPA2 phases are optimised independently for each gain–efficiency combination. For a fixed efficiency, loss is most detrimental between the sample and OPA2 and least detrimental after OPA2. Sum ID provides a greater gain sensitivity improvement than HD throughout the parameter range.}
  \label{fig:HD_GainVsLoss}
\end{figure*}
We now examine how the location of loss within the interferometer affects its sensitivity. In Fig.~\ref{fig:HD_GainVsLoss} we consider how the minimum detectable gain changes as a function of the OPA gains, $R=R_1=R_2$, and efficiency, $\eta$, with the loss occurring between OPA1 and the sample, between the sample and OPA2 and after OPA2, respectively. From Fig.~\ref{fig:NsNtotLoss} we observe that the gain improvement depends on the phase $\phi$ and reaches a minimum at an optimal phase. We therefore optimise $\phi$ independently at each gain–efficiency point. For HD, we further optimise over the LO phase $\gamma$ (Eq.~\eqref{eq:homodyne_operator}).

For a given efficiency, Fig.~\ref{fig:HD_GainVsLoss} shows that loss between the sample and OPA2 is the most detrimental, whereas loss after OPA2 has the smallest effect~\cite{marinoEffectLossesPerformance2012}. This is because vacuum entering between the sample and OPA2 destroys the correlations needed in OPA2 to cancel the squeezing generated by OPA1, whereas loss after OPA2 is more tolerable, since OPA2 has already amplified the fields to around vacuum level~\cite{marinoEffectLossesPerformance2012}. The white dashed lines are contour lines for the HD scheme and the red dash-dotted contours show the corresponding gain improvement for sum ID. Sum ID consistently provides a better detectable gain improvement than HD. In the lossless limit $r^2_{\text{min}}/r^2_{\text{vac}}$ for sum ID is a factor of two (3\,dB) below that for HD at all $R$, consistent with previous results for vacuum-seeded SU(1,1) interferometers~\cite{andersonOptimalPhaseMeasurements2017}. In Fig.~\ref{fig:HD_GainVsLoss}c, the state of the art for single-pass waveguide squeezed light sources~\cite{haGeneration12DB2026} is marked with an orange star.

\begin{figure*}[htb!]
  \centering
  \includegraphics[width=0.99\textwidth]{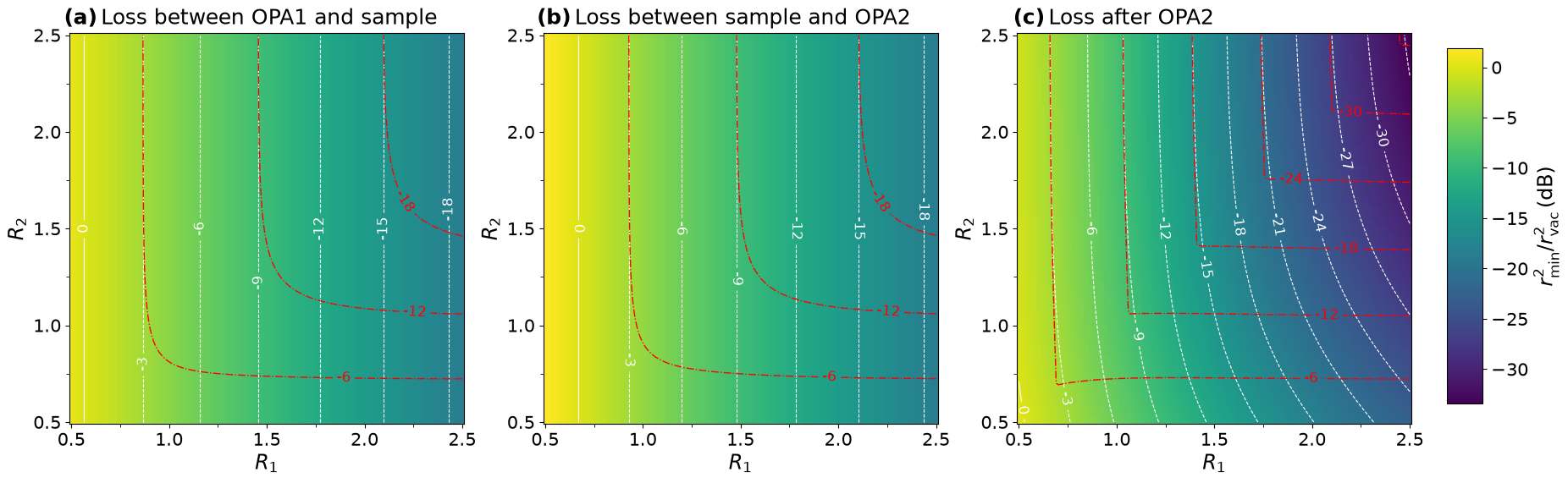} 
  \caption{Contour plots of the detectable gain improvement obtained with HD (background, white dashed lines) and sum ID (red dash-dotted lines) as functions of the two OPA gains, $R_1$ and $R_2$. In each panel, the indicated channel has transmission $\eta=0.8$, while all other channels are lossless. Loss is considered (a) between OPA1 and the sample ($1-\eta_{\text{pre}}$), (b) between the sample and OPA2 ($1-\eta_{\text{post}}$), or (c) after OPA2 ($1-\eta_{\text{det}}$). The LO and OPA2 phases are optimised at each $(R_1,R_2)$ pair. For HD, the gain improvement is independent of $R_2$ when loss occurs inside the interferometer [panels (a) and (b)] and depends only weakly on $R_2$ when loss occurs after OPA2 [panel (c)]. For sum ID, internal loss favours a larger gain in OPA1 than in OPA2, $R_1>R_2$, whereas loss after OPA2 favours balanced gains, $R_1=R_2$.}
  \label{fig:HD_GainVsGain}
\end{figure*}

Next, we examine the effect of unequal OPA gains at a fixed overall efficiency, as shown in Fig.~\ref{fig:HD_GainVsGain}. The overall efficiency is held constant ($\eta=0.8$) across all panels, while the location of the loss is varied. As in Fig.~\ref{fig:HD_GainVsLoss}, we consider loss between OPA1 and the sample, between the sample and OPA2, and after OPA2.

For HD with unequal OPA gains, the detectable gain improvement is independent of the OPA2 gain, $R_2$, when loss occurs inside the interferometer (Fig.~\ref{fig:HD_GainVsGain}a and b). This independence reflects the equivalence to a truncated SU(1,1) interferometer, in which the second OPA can be omitted without reducing the sensitivity~\cite{guptaOptimizedPhaseSensing2018,janaSensitivityEvaluationSU112026a,hongQuantumenhancedDistributedPhase2025}. When loss occurs after OPA2 (Fig.~\ref{fig:HD_GainVsGain}c), however, increasing $R_2$ produces a small improvement in sensitivity. In this case, OPA2 acts as a phase-sensitive amplifier, increasing the robustness of the measurement to detection loss. This behaviour is consistent with previous theoretical and experimental studies~\cite{kawasakiBroadbandGenerationTomography2024a,kwanAmplifiedSqueezedStates2024,svanbergNoiseModellingWaveguide2026,kwanLossTolerantDetectionSqueezed2026}. 

For sum ID, the optimal sensitivity depends on the relative OPA gains. When loss occurs inside the interferometer, the optimum favours a slightly larger gain in OPA1, $R_1>R_2$. When loss occurs after OPA2, however, the optimum remains close to balanced operation, $R_1\approx R_2$; a small gain imbalance in either direction produces only a marginal improvement. Previous studies have shown that increasing the gain of the first OPA can compensate for both internal and detection loss~\cite{giesePhaseSensitivityGainunbalanced2017}, whereas increasing the gain of the second OPA only improves robustness to detection loss~\cite{giesePhaseSensitivityGainunbalanced2017,manceauDetectionLossTolerant2017b}. In the sum ID configuration considered here, the benefits of a gain imbalance are limited, and can even lead to a worse result than maintaining balanced gains, as seen in Fig.~\ref{fig:HD_GainVsGain}c.

\section{Asymmetric loss in signal and idler fields} \label{sec:UnevenLoss}

We now consider asymmetric losses in the signal and idler fields. Such asymmetry arises naturally from the large wavelength separation between the two fields: In aqueous samples, absorption near 1550\,nm makes the idler loss larger than the signal loss and the detectors for the two fields, such as silicon at the signal and InGaAs at the idler wavelength, typically have different quantum efficiencies. The loss asymmetry is defined as \cite{houdeLossAsymmetriesQuantum2019}:
\begin{align}
    &\eta_s = \eta_\text{avg} + \delta(1-\eta_\text{avg}),  \\
    &\eta_i = \eta_\text{avg} - \delta(1-\eta_\text{avg}),
\end{align}
where $\eta_\text{avg}$ is the average efficiency and $\delta\in[0,1]$ is the asymmetry factor. If $\delta=0$ the losses are completely symmetric and if $\delta=1$ the losses are completely asymmetric, i.e.~the signal is lossless and the idler has loss $2(1-\eta_\text{avg})$. 

\begin{figure*}[htb!]
    \centering    
    \includegraphics[width=\textwidth]{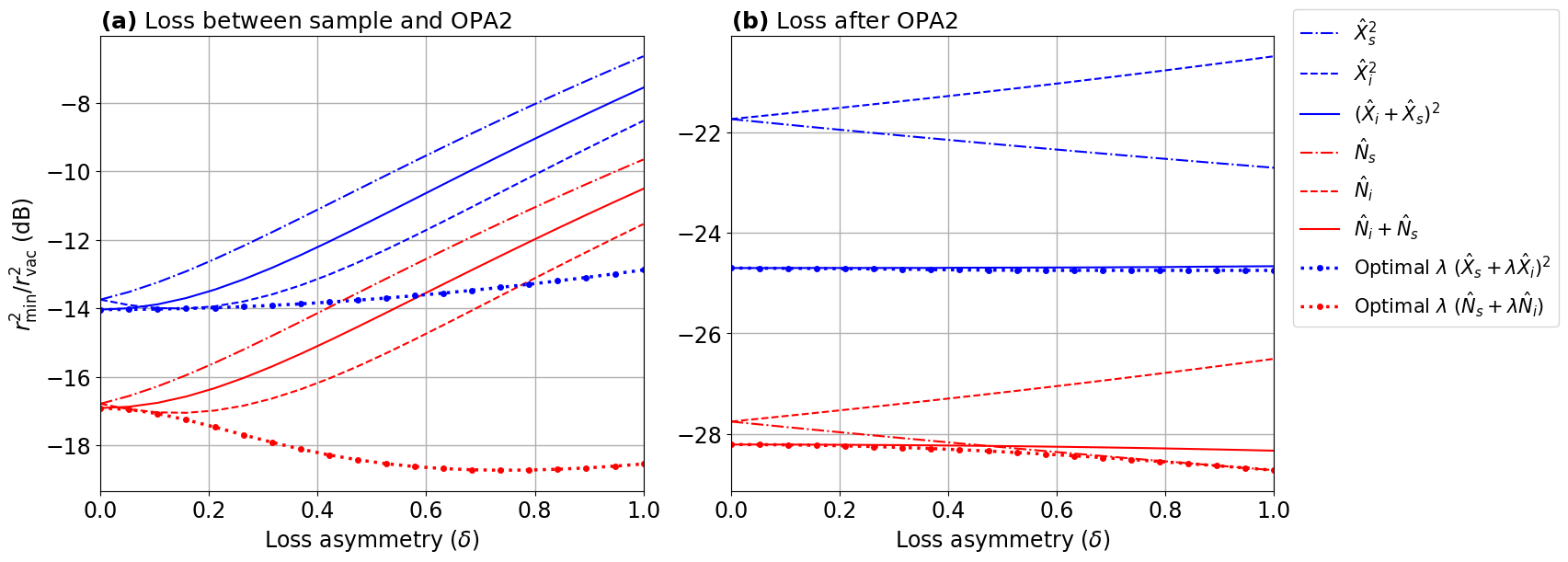}
    \caption{Detectable gain improvement versus loss asymmetry for different detection methods, with $\eta_\text{avg} = 0.8$ and $R_1=R_2=2$. (a) For losses occurring between the sample and OPA2 ($\eta_{\text{post}}$). For symmetric losses, it is best to detect both signal and idler fields together. If the loss asymmetry is large, one needs to find the optimal weighting parameter $\lambda$. (b) For losses occurring after OPA2 ($\eta_{\text{det}}$). For HD, it is always better to detect both fields. For intensity detection, it is better to detect both fields unless there is a large asymmetry ($\delta>0.5$), then it is best to detect only the less lossy field. }
    \label{fig:AsymmetricLoss}
\end{figure*}

Fig.~\ref{fig:AsymmetricLoss} shows the improvement in the minimum detectable Raman gain as a function of loss asymmetry for ID and HD. For each method, we compare four detection strategies: equal-weight joint detection of the signal and idler ($\lambda=1$), signal-only detection, idler-only detection, and joint detection with the optimal weighting $\lambda$. For ID and HD, the joint strategies correspond to Eqs.~\eqref{eq:sumID} and~\eqref{eq:combHD}, respectively, and the single-field strategies to measurements of $\hat{N}_{s,i}$ or $\hat{X}_{s,i}^2$. In each case, we optimise the phase $\phi$ of OPA2 and, for HD, the LO phase $\gamma$.

Fig.~\ref{fig:AsymmetricLoss}a shows the effect of asymmetric loss between the sample and OPA2. For symmetric losses, equal-weight joint detection of the signal and idler fields is optimal, i.e.~the optimal weighting reduces to $\lambda=1$. As the asymmetry increases, the optimal $\lambda$ initially grows above 1, but for substantial asymmetry it becomes negative, so that the idler contribution is subtracted rather than added. The optimally weighted scheme therefore increasingly outperforms both equal-weight and single-field detection, improving on idler-only detection by more than 6\,dB for ID. The relative weighting should thus be optimised whenever the losses are asymmetric.

Without optimal weighting, even a small asymmetry makes idler-only detection preferable to equal-weight joint detection. This may appear counterintuitive, since the idler experiences greater loss than the signal. However, the asymmetry is introduced before OPA2, which mixes the two modes, so the signal and idler fields at its output are each mixtures of the lossy modes. 

For HD, it can also be advantageous to measure only the idler quadrature. Although the idler alone exhibits thermal statistics~\cite{yurkeObtainmentThermalNoise1987}, a change in the Raman gain still produces a measurable relative change in its quadrature noise. However, this approach underperforms optimal weighting by more than 4\,dB for completely asymmetric losses.

Asymmetric loss after OPA2, shown in Fig.~\ref{fig:AsymmetricLoss}b, produces more intuitive behaviour, where the information carried by the lossier field is degraded. For HD, equal-weight joint detection of the signal and idler quadratures is nearly optimal across the full range considered, with optimal weighting providing only a marginal improvement.

For ID, equal-weight joint detection outperforms single-field detection up to a loss asymmetry of $\delta=0.5$; beyond this point, detecting only the less lossy field (here, the signal) performs better. The optimal weighting shifts continuously from even field strengths ($\lambda=1$) for symmetric losses to signal-only detection ($\lambda=0$) for completely asymmetric losses.

A comparison of the two panels also shows that ID consistently provides a smaller minimum detectable gain than HD. Moreover, loss between the sample and OPA2 is substantially more detrimental than loss after OPA2, consistent with the preceding results. In a real system, losses occur at every stage of the interferometer and are generally asymmetric, so reaching the optimal sensitivity is likely to require tuning the relative weighting of the detected fields.

\section{Conclusion} \label{sec:Conclusion}

In this work, we investigated how squeezed light can improve the sensitivity of Raman spectroscopy for biological samples, whose low damage thresholds limit the usable optical power. We proposed a squeezed vacuum enabled CARS configuration based on $\chi^{(2)}$ OPAs, building on the formalism introduced by Michael et al.~\cite{michaelSqueezingenhancedRamanSpectroscopy2019}. We extended the model to include loss at three locations: between OPA1 and the sample, between the sample and OPA2, and after OPA2. For a fixed transmission efficiency, our results show that loss between the sample and OPA2 is the most detrimental to the minimum detectable gain improvement, whereas loss after OPA2 has the smallest effect. 

We considered three detection schemes: ID of the summed signal and idler photon numbers, combined HD of a joint signal--idler quadrature, and separate HD of the individual signal and idler quadratures. With equal weighting and appropriately chosen LO phases, separate HD is equivalent to combined HD, while requiring a substantially smaller detection bandwidth. For symmetric losses, equal-weight detection of both fields is optimal and outperforms single-field detection. For symmetric losses and equal OPA gains, HD is less sensitive than ID by up to 3\,dB in $r^2_{\text{min}}/r^2_{\text{vac}}$ in the lossless limit.

Nevertheless, HD offers several experimental advantages. The strong LO raises the quadrature dependent difference photocurrent above the electronic noise floor, facilitating shot-noise-limited operation. Moreover, when loss occurs inside the interferometer, the HD sensitivity is independent of the OPA2 gain. OPA2 can therefore be omitted in this regime, reducing the configuration to a truncated SU(1,1) interferometer and simplifying its implementation. When loss occurs after OPA2, however, retaining OPA2 can improve loss tolerance through phase-sensitive amplification.

Asymmetric losses change the optimal detection strategy, and the outcome depends on where the loss occurs. For losses between the sample and OPA2, even a small asymmetry makes idler-only detection preferable to equal-weight detection, and optimal weighting improves on idler-only detection by more than 6\,dB for ID and 4\,dB for HD. For losses after OPA2, equal weighting remains nearly optimal for HD, whereas for ID, signal-only detection outperforms equal weighting at large loss asymmetry. Thus, as in seeded configurations, where equal weighting is generally not optimal~\cite{guptaOptimizedPhaseSensing2018}, the relative weighting should be optimised whenever the losses are asymmetric. In practice, ID with two photodetectors and separate HD are therefore preferable to combined HD, since they allow the weighting to be tuned electronically.

Our analysis does not include phase noise, which would set a maximum useful squeezing parameter $R$ and may shift the optimal balance between the OPA gains beyond the shift caused by losses. Previous studies of cascaded OPAs have shown that OPA1 is more sensitive to phase noise than OPA2~\cite{kwanAmplifiedSqueezedStates2024,svanbergNoiseModellingWaveguide2026}. Phase noise may therefore impose a practical upper limit on $R_1$ and favour an unbalanced configuration with $R_2>R_1$. An explicit phase noise model would be required to quantify this shift.

Overall, the proposed $\chi^{(2)}$-based scheme provides a promising and flexible route towards quantum enhanced CARS, particularly for damage sensitive biological and organic samples for which the illumination power cannot be increased arbitrarily.  Its compatibility with several detection strategies allows the implementation to be adapted to practical constraints: sum ID generally offers the greatest sensitivity, whereas separate HD reduces detector-bandwidth requirements and can permit operation without the second OPA in suitable loss regimes. Moreover, the close connection to SU(1,1) interferometry allows established results on loss tolerance, gain balancing, and detection optimisation to be applied to this gain-sensing configuration. The predicted sensitivity enhancement and broad-bandwidth compatibility make this approach a strong candidate for squeezing enhanced CARS.

\section*{Code availability}
All code from this study is freely available on GitHub at \url{https://github.com/ajmbergman/Squeezed-Vacuum-Enabled-CARS/tree/main}. 

\begin{acknowledgments}
This research was supported by the Swedish Research Council (VR starting grant 2023-0519), G{\"o}ran Gustafsson Prize for early career researchers and the Wallenberg Centre for Quantum Technology (WACQT) in Sweden. The authors would also like to thank Sofia Qvarfort for useful discussions.
The authors declare no competing interests.
\end{acknowledgments}

\begin{appendix}

\section{Comparison to seeding with coherent state} \label{app:Coherent_seeding}

We compare the results from the squeezing enhanced SU(1,1)-like setup to conventional CARS, where the idler mode is seeded and the signal mode is measured through ID. The minimum detectable gain for the coherent idler seeded configuration is~\cite{michaelSqueezingenhancedRamanSpectroscopy2019}
\begin{align}
    r_{\min}^2=\frac{1}{4(1+N_\text{avg})},
\end{align}
where $N_\text{avg}$ is the average number of photons in the seeded idler field. At long pulse lengths, the damage threshold is lower for longer wavelengths \cite{Vogel2005FemtosecondLaserNanosurgery}. In the case of the 3000\,cm$^{-1}$ Raman shifts from C-H bonds in exosomes, described in Sec.~\ref{sec:Introduction}, we therefore expect the average photon number in the Stokes (idler) field to be limiting, due to the large wavelength separation between Stokes and anti-Stokes fields.
For a fair comparison to the quantum enhanced sum ID and HD, we therefore equate the average number of photons in the seeded field to the average number of photons in the idler field after passing OPA1, i.e.~we set $\sinh^2(R_1)=N_\text{avg}$.

\begin{figure}[htb!]
    \centering    
    \includegraphics[width=0.45\textwidth]{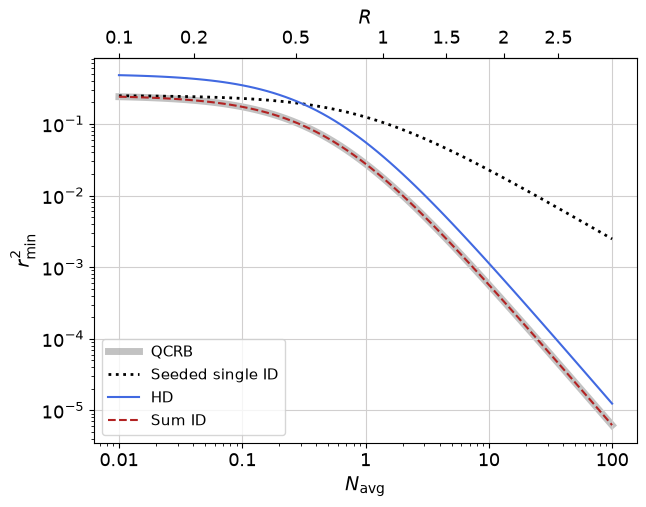}
    \caption{Squared minimum detectable Raman gain, $r^2_{\min}$, for single field ID with coherent state seeding, sum ID, and HD in the absence of loss, together with the quantum Cram\'er--Rao bound (QCRB). Values are absolute and not normalised to vacuum. The seeded field has average photon number $N_\text{avg}$; for sum ID and HD, $R_1=R_2=R$ with $N_\text{avg}=\sinh^2 R$, so that the seeded field contains the same number of photons as the idler field generated by OPA1. Sum ID outperforms coherent seeding for any nonzero gain and saturates the QCRB, whereas HD outperforms coherent seeding only for $R\gtrsim0.5$.}
    \label{fig:CoherentSeeding}
\end{figure}

Fig.~\ref{fig:CoherentSeeding} compares the coherently seeded single field ID benchmark with the quantum enhanced sum ID and HD schemes as a function of the matched average photon number, or equivalently the squeezing gain $R$, in the absence of loss. Unlike the vacuum normalised results presented elsewhere, this figure shows absolute values of $r_{\min}^2$. As a fundamental benchmark, we also show the quantum Cram\'er--Rao bound (QCRB)~\cite{parisQUANTUMESTIMATIONQUANTUM2009}, which limits the sensitivity of any measurement,

\begin{equation}
    r_{\min}^2 \geq \frac{1}{F_Q},
\end{equation}

where $F_Q$ is the quantum Fisher information~\cite{ QFI} of the state at the detector with respect to $r$, evaluated at $r\rightarrow0$.

For any nonzero gain, sum ID yields a lower $r_{\min}^2$ than coherent seeding. The two converge as $R\rightarrow0$, while the advantage of sum ID increases with $R$. Sum ID saturates the QCRB for all $R$ and is therefore the optimal measurement in the lossless case. Consistent with the results in the main text, HD yields $r_{\min,\mathrm{HD}}^2=2r_{\min,\mathrm{sum\,ID}}^2$ at all photon numbers, corresponding to a 3\,dB sensitivity penalty relative to sum ID. Consequently, HD underperforms coherent seeding at low gain but becomes advantageous for moderate squeezing, $R\gtrsim0.5$. Thus, under lossless and matched photon number conditions, both detection schemes outperform coherently seeded CARS at experimentally relevant squeezing levels.

\end{appendix}

\bibliography{bib} 

\end{document}